\documentclass[twocolumn, numberedappendix]{openjournal}

\usepackage[english]{babel}
\usepackage{amsmath}
\usepackage{bm}
\usepackage[dvipsnames]{xcolor}
\definecolor{linkcolor}{rgb}{0.0,0.4,0.5}
\usepackage{xspace}  
\usepackage{etoolbox}      
             
\usepackage{siunitx}
\usepackage{orcidlink}    

\usepackage[T1]{fontenc}
\usepackage{lmodern}
\hypersetup{
    unicode,
    colorlinks=true,
    linkcolor=linkcolor,
    citecolor=linkcolor,
    filecolor=linkcolor,
    urlcolor=linkcolor,
}
\makeatletter
  \patchcmd{\NAT@citex}
    {\@citea\NAT@hyper@{%
      \NAT@nmfmt{\NAT@nm}%
      \hyper@natlinkbreak{\NAT@aysep\NAT@spacechar}{\@citeb\@extra@b@citeb}%
      \NAT@date}}
    {\@citea\NAT@nmfmt{\NAT@nm}%
    \NAT@aysep\NAT@spacechar\NAT@hyper@{\NAT@date}}{}{}
  \patchcmd{\NAT@citex}
    {\@citea\NAT@hyper@{%
      \NAT@nmfmt{\NAT@nm}%
      \hyper@natlinkbreak{\NAT@spacechar\NAT@@open\if*#1*\else#1\NAT@spacechar\fi}%
        {\@citeb\@extra@b@citeb}%
      \NAT@date}}
    {\@citea\NAT@nmfmt{\NAT@nm}%
    \NAT@spacechar\NAT@@open\if*#1*\else#1\NAT@spacechar\fi\NAT@hyper@{\NAT@date}}
    {}{}
\makeatother

\newcommand\blfootnote[1]{%
  \begingroup
  \renewcommand\thefootnote{}\footnote{#1}%
  \addtocounter{footnote}{-1}%
  \endgroup
}

\newcommand{\msun}[0]{\mathrm{M_\odot}}

\newcommand{\rh}[0]{R_\mathrm{h}}
\newcommand{\aegis}[0]{{\small AEGIS}}

\defcitealias{Wang2023}{W+23}

\usepackage{hyperref}

\begin{document}
\title{Ultra-compact dwarfs as tidal remnants of nucleated dwarf galaxies}

\author{Pradyumna Sadhu$^{1,\star}$\orcidlink{0000-0002-3947-6239}}
\author{Laura V. Sales$^{1}$}
\author{Julio F. Navarro$^{2,7}$}
\author{Jens St\"ucker$^{3}$}
\author{Kaixiang Wang$^{4}$}
\author{Eric W. Peng$^{5}$}
\author{Elisa Toloba$^{6}$}

\affiliation{$^1$Department of Physics and Astronomy, University of California, Riverside, CA, 92521, USA \\
$^{2}$ Department of Physics and Astronomy, University of Victoria, Victoria, BC V8P 5C2, Canada \\
$^{3}$ Institute for Astronomy, University of Vienna, Türkenschanzstraße 17, A-1180 Vienna, Austria\\
$^{4}$ Department of Astronomy, Peking University, Beijing, China Kavli Institute for Astronomy and Astrophysics, Peking University, Beijing, China\\
$^{5}$ NSF NOIRLab, 950 N. Cherry Ave., Tucson, AZ 85719, USA\\
$^{6}$ Department of Physics, University of the Pacific, 3601 Pacific Avenue, Stockton, CA 95211, USA\\
$^{7}$ KU-KIST Green School, Korea University\\
}

\blfootnote{$^{\star}$\mbox{Email: \href{mailto:psadh003@ucr.edu}{psadh003@ucr.edu}}}

\begin{abstract}
The origin of ultra-compact dwarfs ( UCDs: $M_*\sim 10^6-10^8M_\odot$, $R_h \sim 10-50$ pc) remains an open question. The two most likely formation scenarios include the tidal evolution of a nucleated dwarf galaxy, and a monolithic scenario dominated by the assembly of a massive star cluster. Recently, the discovery of diffuse stellar envelopes and tidal streams around some UCDs in the Virgo cluster has provided support for the tidal scenario. However, the measured mass and small size of the envelopes are at odds with the expectations from simple  tidal evolutionary tracks of dark matter dominated dwarfs. Here, we use the novel AEGIS analytical framework, which enables the modeling of the tidal disruption of multiple-component galaxies (e.g., a stellar component including nucleus and envelope, embedded in a cuspy dark matter halo), to analyze the mass-size evolution of  nucleated dwarfs in galaxy clusters. 
Nuclei are assumed to contain a small fraction ($\sim 1\%) $ of the total stellar mass, but dominate the gravitational potential in the central regions (inner $\sim 30$ pc).
We find that the inclusion of a nucleus plays a small role in the modest size evolution of the envelope, with its size being only $\sim 15\%$ smaller than in the non-nucleated case, even after its stellar mass has been stripped to $0.1\%$ of its original mass. However, the contrast between nucleus and envelope decreases once the envelope has been substantially stripped, leading to light from the nuclei instead being assigned to the envelope in two-component photometric decompositions.
This biases the inferred envelope sizes smaller, improving agreement with observation. Our results thus support a tidal origin for the ``envelope UCDs'' detected in Virgo and motivate further searches for tidal signatures hiding at lower surface brightnesses. 

\end{abstract}




\section{Introduction}
\label{sec:intro}
Ultra-compact dwarf galaxies (UCDs) are among the densest stellar systems known, with typical stellar masses $M_* \sim 10^{6-8}\,\mathrm{M_\odot}$ and effective radii of $10$ to $50$ pc. They are predominantly found in galaxy clusters \citep{Drinkwater2000, Drinkwater2004}, although  observational biases may play a role in this conclusion \citep{Saifollahi2021}. 

UCDs are appealing targets for a broad range of astrophysical studies, spanning from stellar evolution to galaxy formation and cosmology. For instance, their extreme stellar densities provide a unique environment for stellar collisions which may lead to the formation of exotic supermassive stellar remnants \citep{Gieles2018, Williams2026} or intermediate-mass black holes \citep[e.g., ][]{PortegiesZwart2002,AmaroSeoane2014,Vergara2024}. On galaxy scales, their compact sizes are intriguing given current models of stellar feedback which tend to produce  extended and diffuse dwarfs in simulations \citep{Sales2022}. Cosmologically, they are also relevant, given the number of  studies which suggest the presence of dense, concentrated substructures  perturbing the morphology of gravitationally lensed arcs \citep[e.g., ][]{Vegetti2026}. Understanding the formation and abundance of UCDs therefore warrants further study. 

Two different formation channels are often invoked to explain the origin of UCDs: the tidal stripping of a nucleated dwarf galaxy, or the direct formation of a UCD as a super-massive star cluster. In the stripping picture, a nucleated dwarf loses most of its dark matter halo and stellar envelope, leaving behind a dense luminous remnant \citep[e.g.][]{Bekki2001,Bekki2003,Pfeffer2013,Pfeffer2014,Seth2014,Mayes2021}. This channel is supported by the detection of supermassive black holes in several UCDs \citep{Seth2014, Taylor2025}, by extended star formation histories \citep{Norris2015}, by transitional systems caught during stripping, and by the similarity of UCDs and dwarf galaxy nuclei in color-magnitude diagrams \citep{Brodie2011}. 

In the monolithic star cluster picture, UCDs are simply the high-mass tail of the globular cluster population \citep[e.g.][]{Mieske2002,Mieske2012}, an appealing alternative given the discovery of high-redshift compact objects by JWST \citep[e.g., ][]{Harikane2025}. 

Recent deep imaging of the Virgo cluster as part of the Next Generation Virgo Cluster Survey (NGVS) has revealed the presence of diffuse stellar envelopes around several UCDs \citep[][\citetalias{Wang2023} hereafter]{Wang2023}, with a more detailed analysis presented in \citet{Wang2026}. These observations of diffuse stellar envelopes potentially link nucleated dwarf galaxy progenitors, where nuclei represent only $1$--$5\%$ of the light, with the UCD population, where almost $100\%$ of the light comes from the nucleus.

A total of $68$ ``envelope UCD'' (eUCDs, for short) have been reported, with nuclear-to-total-luminosity fractions ranging between $30-80\%$ \citep{Wang2023, Wang2026}. Moreover, identification of strongly-nucleated dwarf galaxies, defined as those where the nuclei represents more than $\sim10\%$ of the light, completes a sequence in the stellar mass-size plane which potentially charts the evolution of tidally-stripped nucleated dwarfs as they transform into UCDs. 

While appealing, the sequence proposed in \citetalias{Wang2023} is at odds with the theoretical predictions for the mass-size evolution of a dark matter-dominated dwarf inhabiting a cuspy dark matter halo. This may be seen  in their Figure 2, where the solid blue lines show results from the numerical simulations of \citet{Errani2015}. For UCDs to be the descendants of nucleated dwarfs, the size of the envelope of the latter should decrease by over two decades while their stellar mass decreases by a comparatively lesser factor, from $M_*=10^7$ to  $M_*=10^6\msun$. On the other hand, tidal evolutionary models typically predict the opposite trend; that is, large changes in stellar mass accompanied by small changes in size \citep[e.g.][]{Penarrubia2008,Errani2015,Errani2021,Errani2022}. Notably, there is also a well-defined, narrow mass range where these envelopes are detected, $M_*=10^7$ -- $M_*=10^5\msun$, which is not a natural expectation of a continuously evolving process like tidal stripping. 

Two main limitations hinder a proper comparison of tidal disruption models with the observations in \citetalias{Wang2023}. First, the \citet{Errani2015} models apply only to dark matter dominated systems, and are thus not well-suited for describing nucleated dwarf galaxies where the nuclei likely dominate the gravitational potential in the central few parsecs. Second, tidal track models are typically calibrated on high-resolution N-body experiments spanning tidal stripping down to $\sim 1\%$ of the original total mass. This requires extrapolating over several orders of magnitude when applied to the tidally-driven UCD formation scenario, where  nuclei represent a very small fraction of the initial mass.

Directly simulating the evolution of such systems is currently prohibitive. Most  work in the literature has therefore focused on models that ignore the dark matter contribution \citep[e.g., ][]{Pfeffer2013}, or on single-component galaxies where dark matter dominates everywhere \citep[e.g.][]{Penarrubia2008,Errani2015,Errani2021,Errani2022}. In this work we address these shortcomings by using the \aegis\ (Adiabatic Evolution through Gravitationally Induced Stripping) analytical framework \citep{Stucker2026} to study the link between multi-component nucleated dwarf galaxies and UCDs.  
We describe the model in detail in Sec.~\ref{sec:methods}, present our results in Sec.~\ref{sec:results} and summarize our main findings in Sec.~\ref{sec:summary}.

\section{Methods}
\label{sec:methods}

\subsection{The {\small AEGIS} model}

\cite{Stucker2023} introduced the ``Adiabatic Tides'' model, an analytic framework that predicts the asymptotic remnant of a halo which initially follows a Navarro, Frenk and White \citep[][hereafter NFW]{Navarro1996} profile when subjected to an external tidal field. Because the action variables of orbiting particles are conserved if the potential changes adiabatically during tidal evolution, this model offers a first-principles and accurate description of the properties of the asymptotic tidal remnant in an isotropic stripping scenario.

The newer {\small AEGIS}\footnote{We used version 0.8 of {\small AEGIS}, which has been made publicly available at \url{https://github.com/jstuecker/aegis}} (Adiabatic Evolution through Gravitationally Induced Stripping) model extends the Adiabatic Tides framework to follow the evolution of satellite galaxies which may contain multiple (collisionless) components such as a stellar nucleus, a stellar envelope, and a dark matter halo. Specifying the initial density profiles of each component is sufficient to determine the combined initial distribution function, assuming spherical symmetry and isotropy. 
The phase-space distribution (i.e., the distribution of positions and velocities) of each component is then derived through Eddington inversion using the combined gravitational potential of all components, ensuring that the system is in a well-defined equilibrium before stripping.
From that, for a specified strength of the host gravitational field responsible for tidal stripping, {\small AEGIS}  can determine the final equilibrium state of the asymptotic remnant. 
Most relevant to our study is the fact that {\small AEGIS} can model multi-component galaxies without the implicit assumption of dark matter domination at all radii, which is different from other similarly-aimed tidal models in the literature \citep[e.g., ][]{Penarrubia2008, Errani2015, Errani2022}. This makes it an ideal tool to model nucleated dwarf galaxies whose inner regions are likely dominated gravitationally by the nucleus rather than the dark matter halo. 

\aegis\ requires as input the initial density profiles and masses of the satellite components along with the host tidal field. From these, the model returns the energy distributions of the bound remnant for each component. All other quantities used in this work, such as the remnant density profiles, enclosed masses and velocity dispersions are derived by sampling those energy distributions and integrating over velocities or positions to obtain density/light profiles and kinematics, respectively. 

\subsection{Cluster model}

For a given spherically symmetric host potential $\Phi_{\mathrm{host}}$, the tidal field strength exerted by the host, $\lambda$, is computed as $\lambda(r) = (\partial \Phi_{\mathrm{host}} / \partial r)/r$. 
$\lambda(r)$ is also directly related to the mean density of mass within a given radius, which determines the degree of stripping a subhalo is subjected to. {\small AEGIS} uses $\lambda$  to quantify the gravitational field, which should be interpreted as the tidal field strength at the pericentric radius, where most of the stripping takes place. 

\begin{figure}
    \centering
    \includegraphics[width=\columnwidth]{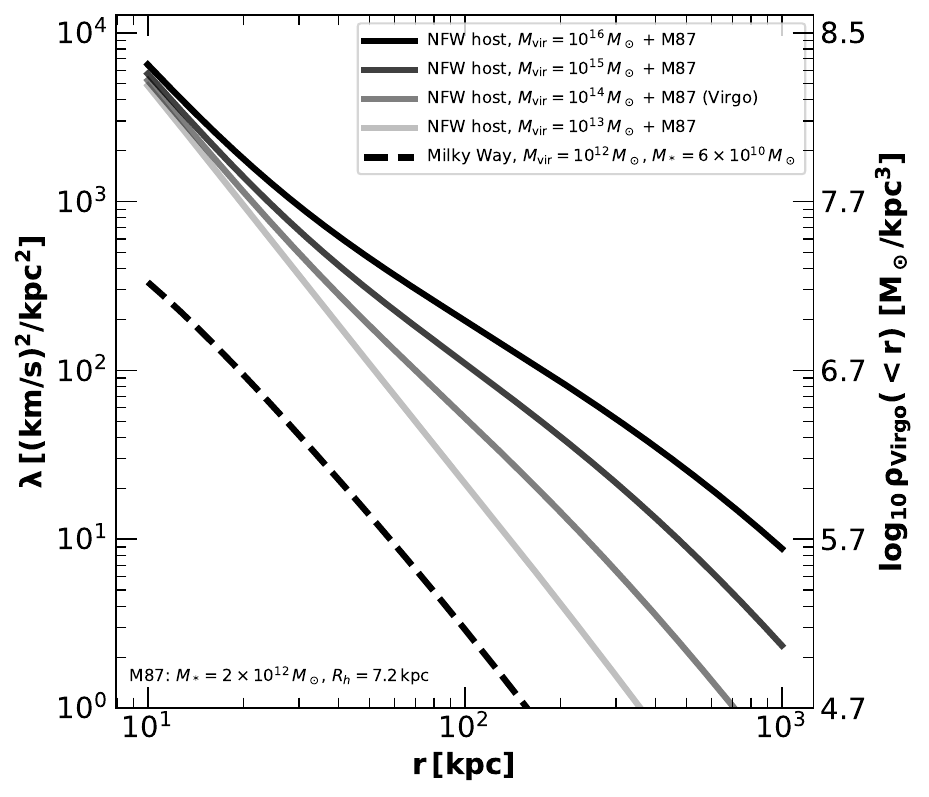}
    \caption{Tidal field strength $\lambda$ as a function of radius for various halos. Solid lines correspond to galaxy clusters with an M87-like brightest central galaxy (BCG) at the center. Decreasing line opacity indicates lower halo masses. The dashed line represents a Milky Way-like halo. The $\lambda$ range that we consider here goes from 1 to 500 (km/s)$^2$ kpc$^{-2}$, which spans the range applicable to the Milky-Way (MW) and clusters, except for the innermost regions of the latter. The right axis shows the corresponding average enclosed density for  Virgo-like clusters.
    }
    \label{fig:lambda_vals}
\end{figure}

Figure~\ref{fig:lambda_vals} shows  $\lambda(r)$  for different host potentials. Solid lines correspond to an M87-like central galaxy, modeled with a de Vaucouleurs profile (stellar mass $2 \times 10^{12}\,\mathrm{M_\odot}$, half-mass radius $7\,\mathrm{kpc}$), embedded in NFW halos of different virial masses. The dashed line shows, for comparison only, the values expected for a  Milky Way-like host where the central galaxy is modeled as an exponential profile (stellar mass $6 \times 10^{10}\,\mathrm{M_\odot}$ and half-light radius of $7\,\mathrm{kpc}$). Together, these curves illustrate how the tidal field strength varies with radius for different environments.

Simulations indicate that satellite galaxies evolve along well-defined tidal tracks \citep{Penarrubia2008,Errani2021}. {\small AEGIS} produces the adiabatic remnant corresponding to the limit where time approaches infinity. Tidal tracks are therefore generated by systematically varying $\lambda$ to mimic different degrees of tidal stripping or mass loss experienced by satellites in a given host potential (see Appendix~\ref{sec:appA} for a verification of this hypothesis). In this work, we varied $\lambda$ between 1 and 500 (in units of $\rm km^2 \rm s^{-2} \rm kpc^{-2}$), which covers the tidal strength from the core till the outskirts of galaxy clusters, as shown in Figure~\ref{fig:lambda_vals}.

\subsection{Nucleated dwarf galaxy model}

We model nucleated dwarf galaxies as composite systems consisting of three distinct components.
\begin{enumerate}
    \item a dark matter halo described by a cuspy NFW profile \citep{Navarro1996}:
\begin{equation}
    \rho_\mathrm{DM}(r) = \frac{\rho_0}{x(1+x)^2},
\end{equation}
where $x = r/r_{s,\mathrm{DM}}$. The density parameter $\rho_0$ and the scale radius $r_{s,\mathrm{DM}}$ are the free parameters of the NFW profile. The quantity $\rho_0$ is related to the virial mass $M_{200}$, defined as the mass enclosed within the radius $r_{200}$, inside which the average density of the halo is 200 times the critical density of the universe, $\rho_\mathrm{crit}$. This relation can be written as
\begin{equation}
    \rho_0 = \rho_\mathrm{crit} \frac{200}{3}\frac{c_\mathrm{DM}^3}{\ln(1+c_\mathrm{DM})-c_\mathrm{DM}/(1+c_\mathrm{DM})},
\end{equation}
where the virial concentration parameter for the NFW profile is given by $c_\mathrm{DM} = r_{200}/r_{s,\mathrm{DM}}$.

\item a stellar envelope which is the main stellar body of the dwarf galaxy. We model this in 3D by deprojecting a S\'ersic profile \cite{Sersic1963} using Abel deprojection \citep{Binney2008}.   

\item a central stellar nucleus modeled as a weakly cored profile that falls off rapidly beyond its half-mass radius. The density profile adopted for the nucleus follows Equation (32) of \citet{SanchezAlmeida2023}:
\begin{equation}
    \rho(r) = \frac{\rho_s}{(r/r_{s})^{c} \left[ 1 + (r/r_s)^{2-c} \right]^{(5-3c)/(2-c)}}
    \label{eq:nucleus_dens}
\end{equation}
where $\rho_s$ and $r_s$ are chosen to match the specified mass of the nucleus and its half-mass radius. Throughout, we fix $c = 0.1$, yielding a profile closely matching a Schuster-Plummer profile. 
\end{enumerate}

We present results for one ``reference galaxy'', which is chosen to be representative of a typical Virgo dwarf elliptical with a nucleus and, when needed, we discuss or show how results vary as the dwarf galaxy model varies. 

Our reference galaxy has an envelope stellar mass of $5 \times 10^8\,\mathrm{M_\odot}$ and a projected half-mass radius $\rh = 1\,\mathrm{kpc}$ with a S\'ersic index $n=0.8$. This mass roughly corresponds to the most likely progenitor based on arguments presented in \citet{Wang2023}; the size is chosen so that it matches the mean mass-size relation of nucleated Virgo dwarfs; the S\'ersic index value is typical of early-type dwarfs in Virgo \citep{Ferrarese2020}. 

The reference galaxy has a nucleus with a mass $3 \times 10^6\,\mathrm{M_\odot}$, and  $r_s = 15\,\mathrm{pc}$. The nucleus represents $\sim1\%$ of the envelope ``light'' in its initial configuration, consistent with  typical  values for nucleated dwarfs \citep{SanchezJansses2019}.

Finally, the reference galaxy has a halo with a virial mass of $10^{11}\,\mathrm{M_\odot}$, motivated by the stellar mass-halo mass relation of \cite{Moster2013}. The NFW model has a concentration of 13.8 to match the concentration-mass relation of \cite{Ludlow2016}.  

\begin{figure*}
    \centering
    \includegraphics[width=\textwidth]{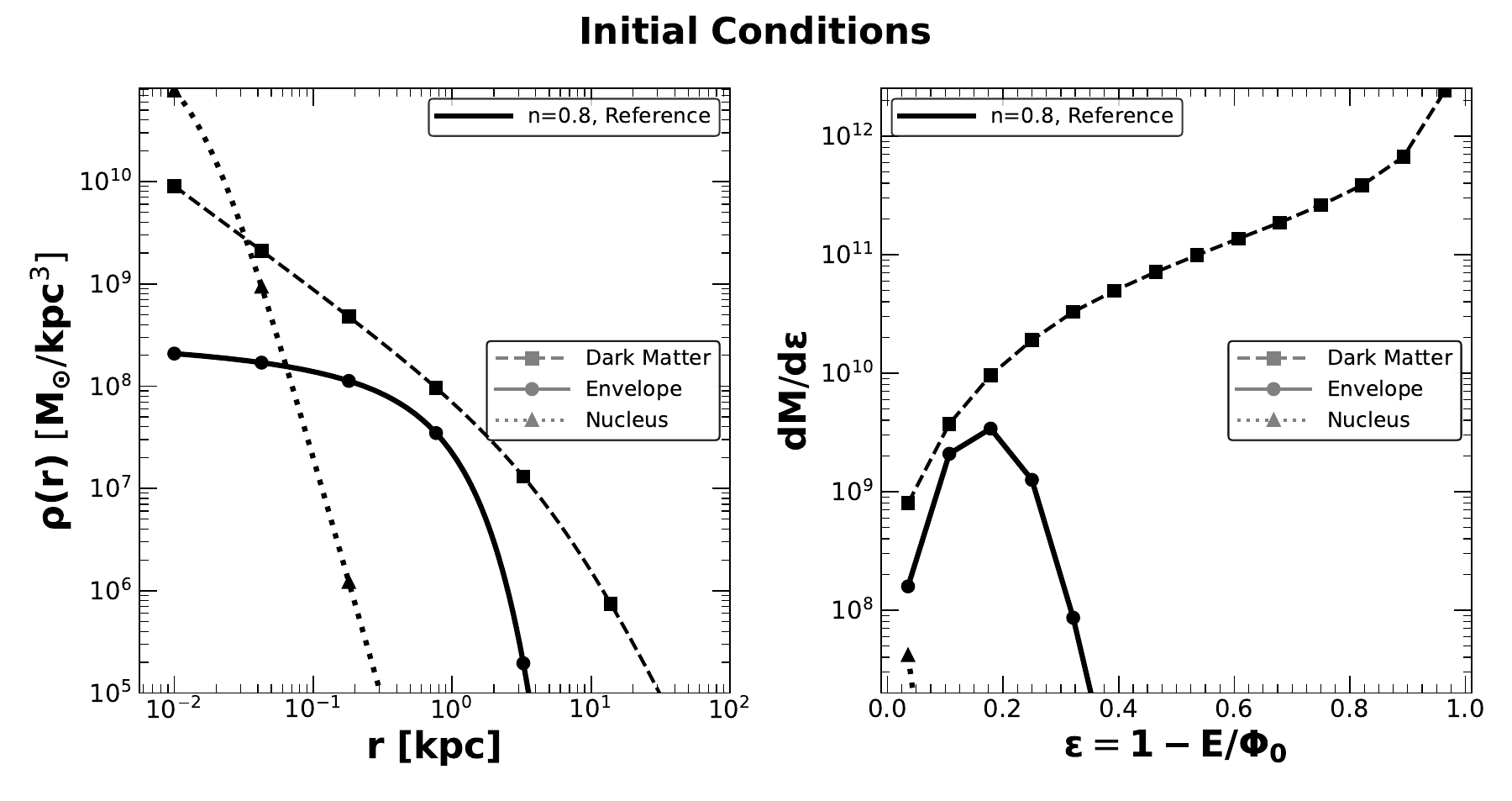}
    \caption{Initial mass density profiles $\rho(r)$ (left) and differential energy distributions $\mathrm{d}M/\mathrm{d}\varepsilon$ (right) of our reference nucleated dwarf  galaxy. Dashed, solid, and dotted lines represent the dark matter halo, stellar envelope, and stellar nucleus, respectively. Here, $\varepsilon = 1-E/\Phi_0$ is defined to be the dimensionless energy, scaled to the value of the central potential. The mean enclosed  density of stars exceeds that of dark matter within the central $\sim 30\,\mathrm{pc}$.
    }
    \label{fig:sers_dens_and_energy_dist}
\end{figure*}

Figure~\ref{fig:sers_dens_and_energy_dist} shows the mass profiles of our reference nucleated dwarf model (left panel) along with the corresponding differential energy distributions (right panel). Each component is shown separately: dark matter halo (dashed with squares), stellar envelope (solid with circles) and nucleus (dotted line with triangles). The nucleus dominates the mass in the inner $\sim 30$ pc, but becomes increasingly less important for larger radii. The plot on the right nicely illustrates that the stellar components are heavily segregated in energy, such that the stellar component is more tightly bound than most of the dark matter within the dwarf galaxy \citep[see also ][]{Penarrubia2008}.

To quantify the overall effect of tidal stripping we shall use the ratio of bound dark matter mass within the radius where the circular velocity peaks ($M(r_{\rm mx})$) to the original value ($M(r_{\rm mx,0})$) \citep[e.g., ][]{Errani2020,Errani2022}.

\subsection{Mock images and {\small GALFIT} fitting}
\label{ssec:galfit}

We construct mock images from \aegis\ outputs and analyze them with {\small GALFIT} \citep{Peng2002}, following as closely as possible the two-component fitting procedure adopted by \citet{Wang2023}. \aegis\ returns the stellar mass density for each component as a function of radius. We project each component to a two-dimensional surface brightness profile using Gauss-Legendre Abel inversion \citep{Binney2008}, convert mass surface density to luminosity surface density assuming a constant mass-to-light ratio $M/L = 1$, and sum the envelope and nucleus profiles to obtain the composite surface brightness.

The composite profile is placed on a square grid of $1000 \times 1000$ pixels with a plate scale of $0.187''\,\mathrm{pixel}^{-1}$, matching the NGVS pixel scale. We adopt a distance to Virgo equal to $16.5\,\mathrm{Mpc}$, consistent with \citet{Wang2023}. Surface brightness is converted to counts per pixel using a photometric zero point of $30\,\mathrm{mag\,pixel^{-1}}$, which corresponds to $26.36\,\mathrm{mag\,arcsec^{-2}}$ at this plate scale, with an exposure time of $t_\mathrm{exp} = 1\,\mathrm{s}$.

The noiseless mock image is convolved with the point-spread function (PSF) measured from an NGVS image in the cluster core region. We then add Poisson source shot noise ($G = 1\,\mathrm{e^{-}\,ADU^{-1}}$), Poisson sky noise with a mean level matched to a surface brightness cut of $\approx 30\,\mathrm{mag\,arcsec^{-2}}$, and Gaussian read noise. Each mock is stored as a FITS file for analysis with {\small GALFIT}. 
Each mock image is fitted with a King profile for the nucleus, a S\'ersic profile for the envelope, and a spatially varying sky component, using the same control setup as \citet{Wang2023}. 
We supply the PSF-convolved, noise-added mock image to GALFIT. The same NGVS PSF used to generate the mock images is also supplied to GALFIT.
For the nucleus, we adopt a King profile (Eq.~13 of \citealt{Peng2010}), holding the shape parameter fixed at $\alpha = 2$ and fitting for the central position, central surface brightness $\mu_0$, core radius $R_\mathrm{c}$, and tidal radius $R_\mathrm{t}$. 
For the envelope, we adopt a S\'ersic profile (Eq.~3 of \citealt{Peng2010}), fitting for the integrated magnitude, effective (half-light) radius $R_\mathrm{e}$, and S\'ersic index $n$ (allowed to vary in the range $0.5 \le n \le 8$).  
The sky level and its linear gradients are allowed to vary freely. 

\begin{figure}
    \centering
    \includegraphics[width=\linewidth]{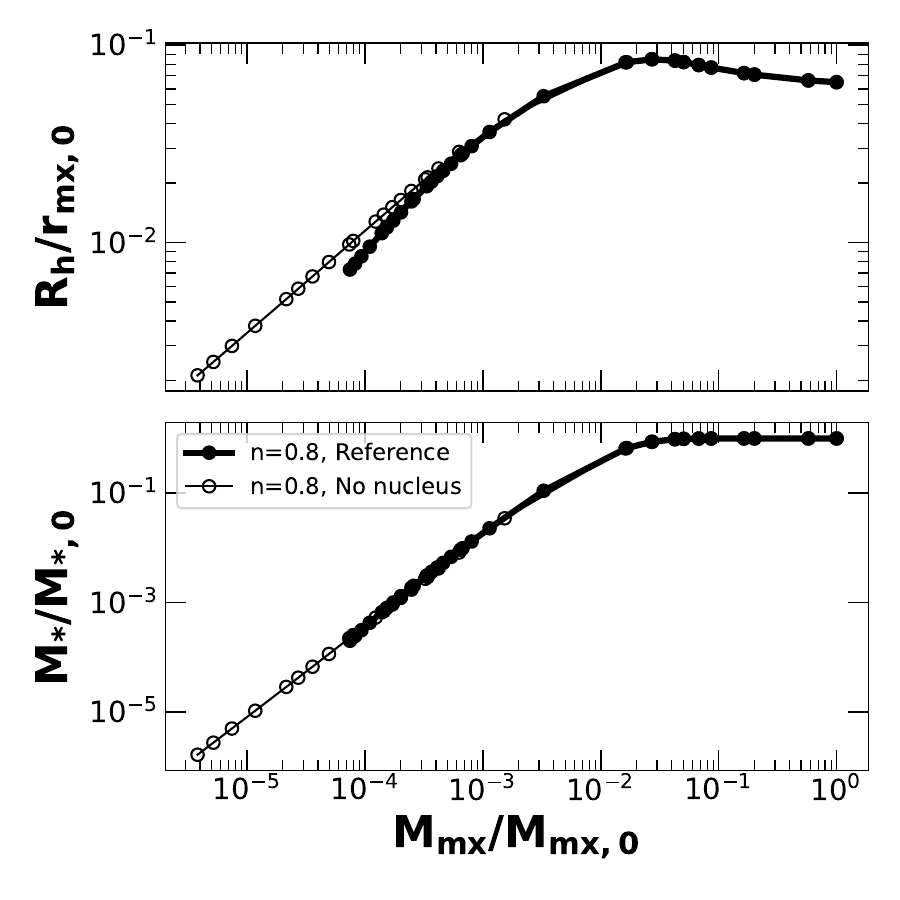}
    \caption{\textit{Top panel}: Evolution of the projected stellar half-mass radius $R_h$, expressed in units of the initial radius where the circular velocity of the dwarf peaks, $r_{\rm mx,0}$. The x-axis is the tidal mass loss parameter, $M_{\rm mx}/M_{\rm mx,0}$, indicating the remnant bound mass in units of the initial one. \textit{Bottom panel}: Evolution of the bound stellar mass fraction of the stellar envelope, $M_{*}/M_{*,0}$.  The thick solid line with filled circles represents our reference nucleated dwarf galaxy, while the thin solid line with open circles represents the same galaxy, without a nucleus. At a fixed mass bound fraction, the effect of including the nucleus is weak.  
    }
    \label{fig:size_mass_mmx}
\end{figure}

\begin{figure*}
    \centering
    \includegraphics[width=\textwidth]{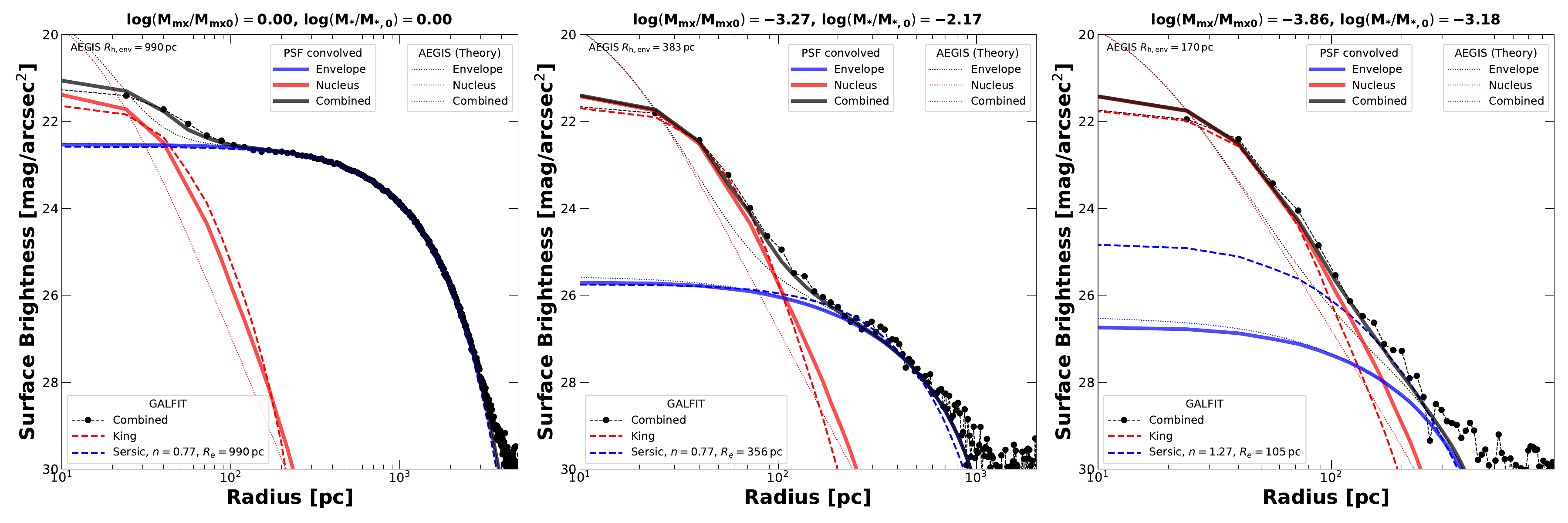}
    \caption{Evolution of the projected surface brightness profile of our reference nucleated dwarf  at three stages of tidal stripping: initial (left), intermediate (middle), and extreme stripping (right). The bound dark matter mass fraction, $M_{\rm mx}/M_{\rm mx,0}$, and bound stellar envelope mass fraction, $M_{\rm *}/M_{\rm *,0}$, are indicated above each panel. Thin dotted lines show the intrinsic surface brightness profiles of the total stellar component (black), stellar envelope (blue), and nucleus (red) predicted by \textsc{AEGIS}. Thick solid lines show the corresponding profiles after convolution with the PSF. Black points connected by dashed lines represent mock observations generated by including PSF effects and observational noise. Dashed blue and red lines show the S\'ersic and King components, respectively, of a joint fit to the mock profiles using \textsc{GALFIT}. The effective radii obtained from the S\'ersic fits are listed in the legends, while the half-light radii measured directly from AEGIS are shown in the upper-left corners. As tidal stripping proceeds, the stellar envelope becomes fainter, and the decomposition into the nucleus and envelope becomes increasingly unreliable in the presence of observational noise. 
    }
    \label{fig:profiles}
\end{figure*}

\section{Results}
\label{sec:results}

\subsection{Tidal evolution of nucleated dwarfs}
\label{sec:tidal_evolution}

Figure~\ref{fig:size_mass_mmx} shows the evolution of the projected half-mass radius $\rh$ and stellar mass $M_*$ of the stellar envelope as a function of the tidal mass loss parameter, $M_{\rm mx}/M_{\rm mx,0}$.  To understand the role of the nuclei in the structure of the remnant, we compare the tidal tracks predicted in our reference model with and without including the nucleus (black  filled circles vs. gray open circles, respectively) when exposed to the same tidal field strengths; $\lambda = 1$-$500$.

The presence of the nucleus makes the inner regions of the satellite more robust to tidal disruption, but the effect on the size evolution of the envelope is weak. The nucleated satellite retain  a larger fraction of its dark matter mass than its non-nucleated counterpart. Note that the leftmost points in Figure~\ref{fig:size_mass_mmx} correspond to the largest value of $\lambda$; without a nucleus this leads to a mass loss parameter below $10^{-5}$, compared with $\sim 10^{-4}$ when the nucleus is present.  

For a given mass loss, the predictions for the size of the envelope agree well for the nucleated and non-nucleated cases, although the envelope is $\sim 15\%$ smaller in the nucleated case at the maximum ($10^{-4}$) common mass loss parameter. 

In agreement with previous work, we find that stellar mass is more strongly affected by tidal stripping than size, evident in Figure~\ref{fig:size_mass_mmx} by the different scales of the y-axis of the stellar mass (bottom) and size (top) panels. This means that, under the effect of tides, satellites decrease their mass (and surface brightness) more rapidly than their size, highlighting the challenge to explain the small sizes ($\sim 30 \rm - 200$ pc) of the envelopes in eUCDs reported in \citet{Wang2023}. 

The evolution of the combined stellar profile with nucleus and envelope can be appreciated in Figure~\ref{fig:profiles}. The panels show the projected stellar mass profiles at 3 different stripping stages: initial (left), and for bound stellar mass fractions $7\times10^{-3}$ (middle) and $7 \times 10^{-4}$ (right). The dotted thin lines show the theoretical profiles from \aegis\  for the nucleus (red), the envelope (blue) and the total combined (black).

The dashed lines in each panel are the result of using GALFIT to infer the parameters of the nucleus (red) and envelope (blue) from the images prepared including observational effects discussed in Sec.~\ref{ssec:galfit}, such as PSF blurring and noise. The filled black circles indicate the total surface brightness profile measured directly from the generated mock image. Convolution with the PSF (modeled to match NGVS data) flattens the inner regions of the light profile and the addition of noise affects mainly the outskirts of the profile, resulting in a surface brightness cut $\approx30$ mag/arcsec$^2$ adopted here. 

As expected, the stripping of the envelope sets in first, decreasing its central surface brightness and truncating its radial extent as a result of the tidal removal of the outer mass shells. The projected half-light size of the envelope is listed in each panel, showing a substantial decrease from $\sim 1$ kpc to $170$ pc in the most stripped case (right panel). Also as expected, tidal stripping affects the nucleus much less, with negligible effects for the cases shown in Figure~\ref{fig:profiles}.  

The GALFIT decompositions (which adopt a King model for the nucleus and a variable $n$ S\'ersic profile for the envelope) seem to return fairly accurate parameters for the envelope in the left and middle panels (note  the reasonable agreement between the thick solid and the thin dashed blue lines), albeit a bias toward a smaller effective radius has already appeared in the middle. The lower left legend in each panel  lists the properties of the fit for the envelope, showing a S\'ersic index $n\sim 0.8$ and a half-light radius $R_e = 990$ pc and $356$ pc, to be compared to $R_{\rm h,env}= 1000$ and $383$ pc, respectively. (Note that we use $R_e$ to emphasize that it is derived from the mock images by GALFIT and is not necessarily the same as the one measured directly from the projection of the theoretical predictions, $R_{\rm h,env}$.)

The fidelity with which the parameters of the envelope are recovered worsens as stripping progresses. In particular, we find that the effective radius of the envelope is systematically smaller than the true one, as seen by comparing $R_e$ and  $R_{\rm h,env}$ quoted in the rightmost panel. This effect typically starts once the envelope has been sufficiently stripped to become comparable in mass to the nucleus. When this happens, the two-component fit becomes degenerate and tends to assign light from the nucleus to the envelope, leading to smaller values of $R_e$ and a larger fraction of the light compared with the true values from the model. For the particular case shown in the rightmost panel, the effective radius is underestimated by $\approx 40\%$, while the stellar mass of the envelope is overestimated by a factor of 0.6.  The severity of this effect increases as the surface brightness in the outskirts of the envelope approaches the background noise, as in the rightmost panel, where only a small radial range is available for GALFIT to fit the envelope.

\begin{figure}
    \centering
    \includegraphics[width=1\linewidth]{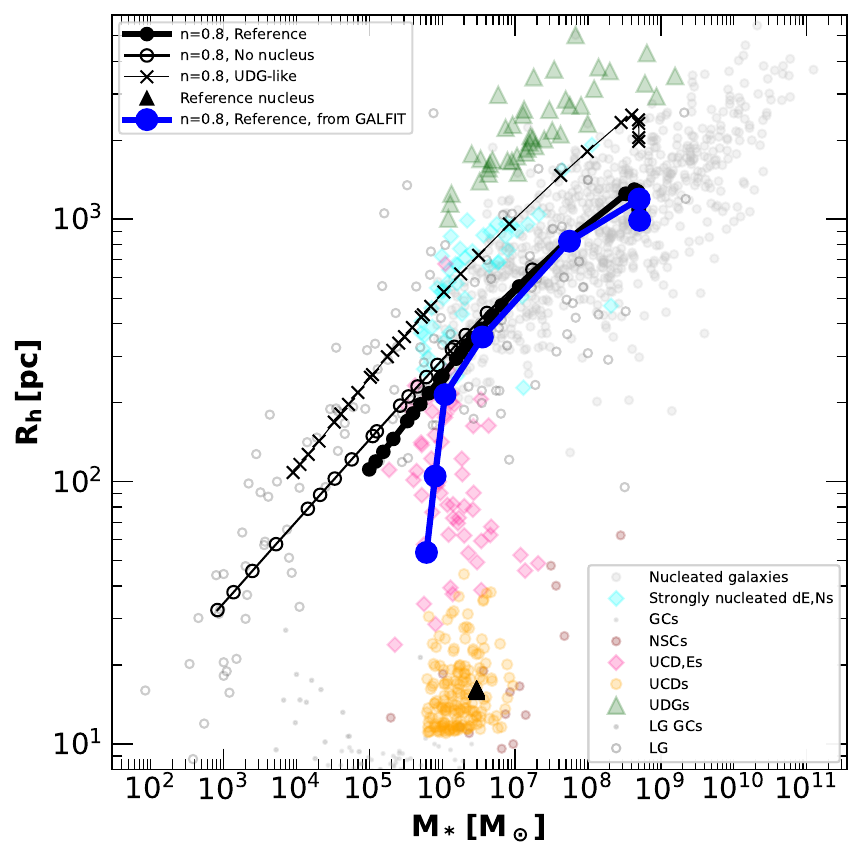}
    \caption{The tidal evolution of our reference nucleated dwarf galaxy (and its variants), compared with observed satellite galaxies from the Local Group and Virgo cluster (gray symbols). The projected stellar half-mass radius $R_{\rm h}$ is plotted against the stellar mass $M_{*}$. The thick black line with filled circles shows the tidal track of our reference nucleated galaxy with a S\'ersic index of $n=0.8$, while the thin black line with open circles shows the same galaxy without a nucleus. The thin black line with crosses corresponds to a progenitor nucleated galaxy with a more extended stellar envelope, similar to an ultra-diffuse galaxy (UDG) progenitor. The black filled triangle marks the initial mass and size of the stellar nucleus, which is chosen to match the observed UCDs. The thick blue line with filled circles shows the tidal track inferred from the S\'ersic component fitted to mock observations using GALFIT. 
    Colored and gray markers show observed populations of nucleated galaxies, ultra-diffuse galaxies (UDGs), ultra-compact dwarfs (UCDs), nuclear star clusters (NSCs) and globular clusters (GCs) from the Local Group \protect{\citep{McConnachie2012}} and Virgo cluster \protect{\citep{Wang2023}}, as indicated in the legend.
    }
    \label{fig:mass_size}
\end{figure}

We compare in Figure~\ref{fig:mass_size} the evolution of the remnant in the stellar mass-size plane to the observed properties of several dwarf populations of interest. Colored symbols highlight the populations considered in \citet{Wang2023}, including ultra-diffuse dwarfs (UDGs, green triangles), envelopes of strongly nucleated dwarf ellipticals (dE,Ns, cyan diamonds) and of eUCDs (short for UCDs with envelopes, pink) and finally yellow for UCDs. Note that the yellow symbols include UCDs as well as the nuclei component of  eUCDs and dE,Ns, for which the envelope is shown in cyan or pink. 

Black thick line with filled circles show the evolution of our reference nucleated dwarf in \aegis\ as tidal evolution proceeds. As expected from Figure~\ref{fig:size_mass_mmx}, the evolution in size is not as pronounced as that of the mass, and the stripped envelopes shift away from the loci delineated by the colored symbols. However, once observational effects are taken into account (thick blue line and filled symbols), 
we find much better agreement between the tidally-evolved nucleated dwarfs and observed envelopes.

Regarding the progenitor morphology, we find qualitatively similar results when varying the S\'ersic profile index in the range $n=0.8$ - $2$ (following the most representative values measured in dE in the Virgo cluster), although we note that applying the observational pipeline results in a larger mismatch between theoretical and recovered effective radius for shallower indices, resulting in envelopes with $n= 0.8$-$1$ in better agreement with eUCDs compared to $n \sim 2$. A caveat to keep in mind is that \aegis\ returns the properties of the remnant in equilibrium, which does not include stars that have been stripped but have not yet had the time to move away from their progenitor. As such, the exact shape of the profiles close to the background noise may not be strongly constrained by our model, especially in cases still undergoing active stripping.

Our main conclusions remain robust to modest variations in the initial halo mass and envelope size. 
For example, the thin black line with cross symbols in Figure~\ref{fig:mass_size} shows the evolution expected for the envelope of a nucleated UDG-like progenitor, instead of a ``normal'' nucleated dwarf (black line with filled circles). More extended progenitors may help explain the large envelopes of some strongly nucleated dwarfs (cyan points), as originally proposed in \citet{Wang2023}. Note that considering observational effects would curve the thin crossed black line downwards, in a similar fashion to the thick blue curve; we do not show it to improve figure readability. 

For completeness, we show the evolutionary track of our reference model without a nucleus (thin black line with open circles), which extends further to the left to reflect the larger degree of stripping experienced in that case. Note that tidal evolution tends to move dwarfs along the mass-size relation, which helps explain the tightness of this fundamental scaling law in dwarfs \citep{Penarrubia2008,Sadhu2026}. The stripping of progenitors with lower stellar mass than considered here may therefore result in a fainter population of envelopes (and nuclei) that is yet to be discovered once photometric sensitivity and spatial resolution improve in upcoming surveys. 

\section{Summary and discussion}
\label{sec:summary}

We use tidal tracks to assess a possible link between nucleated dwarf galaxies and the formation of ultra-compact dwarfs (UCDs) which may occur after tidal stripping removes the main body of the galaxy and leaves the central nucleus relatively undisturbed. In particular, our study focuses on the intermediate stages and the properties (mass and size) of the recently detected faint envelopes around UCDs reported in \citet{Wang2023} as possible missing links in the UCD tidal formation scenario. 

Our study models satellites as three-component systems consisting of a cuspy NFW dark matter halo, a stellar nucleus, and an $n=0.8$ S\'ersic-profile stellar envelope. We assume orbits with pericenters in the range 30-700 kpc in a host potential consistent with the mass of the Virgo cluster. 

Our main result, summarized in Figure~\ref{fig:mass_size}, is that the faint envelopes discovered around UCDs (or eUCDs) can be explained by the tidal disruption of a nucleated dwarf progenitor with mass $M_* \sim 5 \times 10^{8}\; \rm M_\odot$ that has lost $\gtrsim95\%$ of its stellar mass, as proposed in \citet{Wang2023}. However, the good agreement is obtained only after carefully measuring the predicted sizes in mock images generated from our theoretical predictions and passing them through a pipeline similar to that used to analyze the observational data. 

In particular, considering the effects of PSF convolution, noise, and two-component {\small GALFIT} fitting can result on inferred envelope sizes that are smaller than those in the theoretical model. This effect becomes significant once the envelope and the nucleus are comparable in mass (or light), which enhances the degeneracy of the two-component fitting. This results in a transfer of light from the nuclei to the envelope, lowering the estimated envelope sizes to the observed range $30$ - $200$ pc. Our results have several implications. 

The first one is that our proposed scenario naturally explains the narrow mass range in which the envelopes have been discovered, which spans $M_*\sim 10^5$ - $10^7\; \rm M_\odot$. This is the range where the luminosity of the envelope is comparable to that of the nucleus (population of UCDs), maximizing the degeneracies in the two-profile fits. 

The second point worth noticing is that explaining the more extended envelopes in the range $200$ - $1000$ pc requires starting with initially more extended progenitors, also in agreement with \citet{Wang2023}. Our results require a population with a mix of sizes to explain the full radial extent of envelopes rather than a single progenitor being an extended or ultra-diffuse dwarf. In other words, we find that extended and normal nucleated dwarfs are consistent with the range of sizes measured in eUCDs.

Lastly, by considering observational effects we are able to explain the formation of UCDs and their intermediate stages as strongly nucleated dwarfs and eUCDs all with the cuspy dark matter halo profiles predicted in the cold dark matter (CDM) model. Alternative explanations requiring a dark matter core, for example, self-interacting dark matter (SIDM) have also been proposed \citep{Zeng2025}. Some interesting differences arise between these two scenarios. For example, the progenitor required in \citet{Zeng2025} to match the average mass and size of the faint envelopes in eUCDs seems to be substantially less massive than in our case, with $M_* \sim 2 \times 10^7\; \rm M_\odot$ in their Figure12b compared to $M_* \sim 5 \times 10^{8}\; \rm M_\odot$ in our paper. We note that a progenitor as massive as the one considered here is motivated by the colors in the envelopes \citep{Wang2023} as well as the typical light ratio between the nuclei and the stellar body in nucleated dwarfs ($\sim 1\%$). A low mass progenitor with $M_* \sim 2 \times 10^7\; \rm M_\odot$ would likely harbor a nucleus that is too low in mass compared with the UCD and eUCDs reported in \citet{Wang2023}, also raising the question of why the envelopes of brighter progenitors have eluded detection when they should have been brighter and therefore easier to detect. 

Ultimately, the level of stripping needed in both these scenarios (CDM vs. SIDM/cored profile) seems to be quite different, a point that can be explored in order to disentangle the viability of either formation path. The CDM scenario invoked here requires the stripping of most of the material in the satellite, including not only the body of stars to leave a lean envelope with $\sim 1\%$ of its original value, but also most of the dark matter content of the satellite. For example, the remnants of our progenitor contain $7.9$, $5.7$ and $3.6 \times 10^6\; \rm M_\odot$ in dark matter mass within 300 pc when the envelope size is approximately $200$, $100$ and $50$ pc (bottom 3 points in the blue curve in Figure~\ref{fig:mass_size}). This is only $\sim 7$-$15\%$ of the initial dark matter mass within that radius, with important implications for the impact of objects like eUCDs in gravitational lensing detections \citep[e.g., ][]{Vegetti2026} as well as on the specific kinematics expected for stars within these envelopes. 

The tidal origin of eUCDs will be confirmed if tidal signatures such as shells and streams are detected at lower surface brightnesses. In addition, constraints on the colors, metallicities and ages of the envelopes can help better pin down the mass of the progenitors and, through that, the necessary degree of stripping required to match the mass and size of the envelopes. This is likely to shed light on the cored versus cuspy distribution of the dark matter, adding important new information for dark matter physics. On the other hand, if deeper observations were to return no clear signature of stripping lurking at lower surface brightnesses, it would strongly suggest the need for an alternative formation scenario for such compact dwarf galaxies in the local universe. The presence of many such compact galaxies at the high-mass end of the spectrum reported recently in JWST data provides an attractive possibility to be considered if extrapolated to the much smaller stellar mass regime of UCDs. 

\section*{Acknowledgements}

PS and LVS are grateful for partial financial support from NSF-CAREER-1945310 and NSF-AST-2408339 grants. LVS acknowledges the hospitality of the Max-Planck Institute for Astrophysics, where some of this work was completed, and helpful discussions with Simon White. This research was supported in part by grant NSF PHY-2309135 to the Kavli Institute for Theoretical Physics (KITP). Computations were performed using the computer clusters and data storage resources of the HPCC, which were funded by grants from NSF (MRI-2215705, MRI-1429826) and NIH (1S10OD016290-01A1). JS acknowledges support from the Austrian Science Fund (FWF) under the ESPRIT project number ESP 705-N.





\bibliographystyle{mnras}
\bibliography{refs} 




\appendix

\section{Verification of {\small AEGIS}}
\label{sec:appA}

{\small AEGIS} returns the adiabatic remnant of a satellite at a specified tidal field strength $\lambda$ and does not integrate the satellite along an orbit. In the main text, we therefore identify successive values of $\lambda$ with successive stages of mass loss. Here, we compare the resulting tracks with the time-dependent $N$-body calculations of \citet{Errani2022}.

The comparison is restricted to a configuration that can be matched to \citet{Errani2022} and differs from that of the nucleated S\'ersic models used in the main paper. A stellar component of mass $5 \times 10^8\,\mathrm{M_\odot}$ is embedded within an NFW halo of virial mass $10^{11}\,\mathrm{M_\odot}$ and concentration $c=13.8$ \citep{Ludlow2016}. Neither calculation includes a stellar nucleus. \citet{Errani2022} assign stellar identities to a subset of dark-matter particles such that the stars follow an energy distribution with $\alpha=\beta=3$, where $\alpha$ and $\beta$ parametrize the initial binding-energy distribution (their Equation~13). They note that this distribution is close to a three-dimensional exponential, for which the corresponding parameters are $\alpha=3.3$ and $\beta=4.0$. We therefore adopt a three-dimensional exponential stellar density profile in {\small AEGIS}. Stars contribute to the gravitational potential in {\small AEGIS}, whereas in \citet{Errani2022} they are painted tracers within an NFW subhalo. Both calculations assume velocity isotropy.

We consider four initial embeddings, $R_h/r_{\mathrm{mx0}}=1/2$, $1/4$, $1/8$ and $1/16$, corresponding to the $\alpha=\beta=3$ tracks in figure~F1 of \citet{Errani2022}. $R_h$ denotes the projected half-mass radius and $r_{\mathrm{mx0}}$ the radius of maximum circular velocity of the unevolved NFW halo. For the halo adopted here these ratios imply $R_h=7.67$, $3.83$, $1.92$ and $0.96\,\mathrm{kpc}$. The two most extended models exceed the sizes of typical observed dwarfs. Because the \citet{Errani2022} tracks are scalable, this is immaterial for the present test, which concerns the correspondence between the two methods rather than a match to a particular observed population. A mass-to-light ratio of unity in the $g'$ band is assumed so that $R_h$ may be compared directly with the sizes reported by \citet{Errani2022}.

\begin{figure*}
    \centering
    \includegraphics[width=\textwidth]{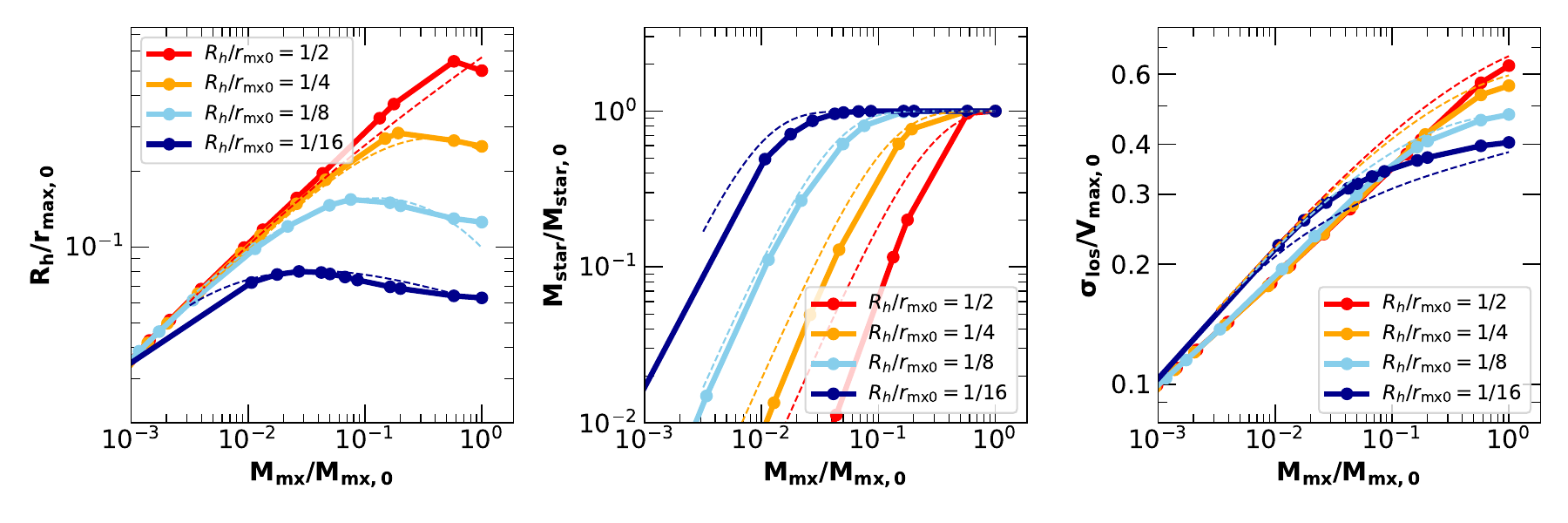}
    \caption{Tidal tracks from {\small AEGIS} (thick solid lines) compared with the $N$-body tracks of \citet{Errani2022} (dashed lines), digitized from their figure~F1 for $\alpha=\beta=3$. The {\small AEGIS} satellites comprise a $5\times10^8\,\mathrm{M_\odot}$ three-dimensional exponential stellar component in a $10^{11}\,\mathrm{M_\odot}$ NFW halo with $c=13.8$ and no nucleus. Red, orange, light blue and dark blue correspond to initial $R_h/r_{\mathrm{mx0}}=1/2$, $1/4$, $1/8$ and $1/16$. All quantities are shown as a function of $M_{\mathrm{mx}}/M_{\mathrm{mx0}}$. Left: projected half-mass radius $R_h/r_{\mathrm{mx0}}$. Center: bound stellar mass $M_*/M_{*,0}$. Right: line-of-sight velocity dispersion $\sigma_{\mathrm{los}}/V_{\mathrm{mx0}}$.}
    \label{fig:e22_comparison}
\end{figure*}

The $N$-body tracks in Figure~\ref{fig:e22_comparison} are digitized from Figure~F1 of \citet{Errani2022}. When evolution is expressed in terms of the dark-matter mass remaining within the radius of maximum circular velocity, $M_{\mathrm{mx}}/M_{\mathrm{mx0}}$, the tracks are approximately independent of orbit. The {\small AEGIS} models are evolved over $\lambda=0$--$500$ with the sampling used in the main text. At each $\lambda$ we evaluate $M_{\mathrm{mx}}/M_{\mathrm{mx0}}$ together with the remnant stellar size, bound stellar mass and line-of-sight velocity dispersion, and plot both sets of models against $M_{\mathrm{mx}}/M_{\mathrm{mx0}}$.

Figure~\ref{fig:e22_comparison} compares the {\small AEGIS} tracks with those of \citet{Errani2022}. The $R_h$ tracks are in good agreement over the full range of $M_{\mathrm{mx}}/M_{\mathrm{mx0}}$. This supports the use of a $\lambda$ sequence in {\small AEGIS} as a proxy for the time-dependent stripping followed in the simulations. The stellar-mass tracks have similar shapes, but {\small AEGIS} predictions lie systematically below that of \citet{Errani2022}. The offset is mostly a consequence of the adiabatic treatment. {\small AEGIS} imposes a sharp cut in energy, whereas in the simulations particles above a given energy are removed only as $t\to\infty$, so a larger stellar mass remains bound at fixed $M_{\mathrm{mx}}/M_{\mathrm{mx0}}$. The velocity-dispersion tracks are in poorer agreement, a topic we defer to a future study since it does not impact the results presented and discussed in this manuscript. 

\end{document}